\documentclass[aps,pra,twocolumn,showpacs]{revtex4-2}

\usepackage{amsmath,amssymb,amsfonts}
\usepackage{booktabs}
\usepackage{graphicx}

\usepackage{hyperref}
\hypersetup{
	pdftitle = {Negativity is not monogamous on mixed states},
	pdfauthor = {Yu Guo},
	colorlinks = true,
	urlcolor  = blue,         % color of external links
	linkcolor = red,     % color of internal links
	citecolor = blue,    % color of links to bibliography
	filecolor = darkred       % color of file links
}
\newtheorem{theorem}{Theorem}
\newtheorem{proposition}{Proposition}

\newenvironment{conjecture}{\par\noindent\textbf{Conjecture.}\quad\itshape}{\par}
\newtheorem{eg}{Example}

\newenvironment{proof}{\par\noindent\textit{Proof.}\quad}{\ifhmode\unskip\parfillskip=0pt\hfill$\blacksquare$\par\else\par\noindent\hfill$\blacksquare$\par\fi}

\providecommand{\ket}[1]{\lvert #1\rangle}
\providecommand{\bra}[1]{\langle #1\rvert}
\providecommand{\Tr}{\operatorname{Tr}}
\providecommand{\norm}[1]{\lVert #1\rVert}
\providecommand{\abs}[1]{\lvert #1\rvert}
\providecommand{\ptr}[1]{\operatorname{Tr}_{#1}}
\providecommand{\Ncr}[1]{N^{\mathrm{cr}}_{#1}}
\providecommand{\Ncrg}{N^{\mathrm{cr}}}

\newcommand{\bea}{\begin{eqnarray}}
	\newcommand{\eea}{\end{eqnarray}}
\newcommand{\be}{\begin{equation}}
	\newcommand{\ee}{\end{equation}}
\newcommand{\ba}{\begin{equation}\begin{aligned}}
		\newcommand{\ea}{\end{aligned}\end{equation}}
\newcommand{\rank}{\operatorname{rank}}

\newcommand{\beax}{\begin{eqnarray*}}
	\newcommand{\eeax}{\end{eqnarray*}}
\newcommand{\bex}{\begin{equation*}}
	\newcommand{\eex}{\end{equation*}}

\begin{document}

\title{Negativity is not monogamous on mixed states}

%% Please insert the actual author(s) and affiliation(s) before submission.

\author{Yu Guo}
\email{guoyu3@aliyun.com}
%\author{Fei He}

\affiliation{School of Mathematical Sciences, Inner Mongolia University, Hohhot, Inner Mongolia 010021, People's Republic of China}
\affiliation{Inner Mongolia Key Laboratory of Mathematical Modeling and Scientific Computing, Inner Mongolia University, Hohhot, Inner Mongolia 010021, People's Republic of China}

%\author{Shuanping Du}

%\affiliation{School of Mathematical Sciences, Xiamen University, Xiamen, Fujian, 361000, People's Republic of China}
%\date{\today}
\pacs{03.67.Mn, 03.65.Ud}

\begin{abstract}
Whether the negativity itself is monogamous on mixed tripartite states has remained an open question, even though its convex-roof extension is monogamous [Y. Guo and G. Gour, Phys. Rev. A 99, 042305 (2019)] and the squared-negativity obeys a monogamy inequality for all pure states [L.\ Lyu, arXiv:2611.40361 (2026)]. We answer this question in the negative. We construct mixed states that violate the disentangling condition and thereby rule out any power of the negativity as a monogamous measure in fixed finite dimensions. We further show that the monogamy inequality for the squared-negativity can be violated for certain tripartite mixed states, even though these states satisfy the disentangling condition. Both failures require a positive convexity gap between the negativity and its convex roof, but such a gap is not by itself sufficient; this yields a conditional monogamy criterion. Since monogamy is generally regarded as an intrinsic feature of quantum entanglement, these violations indicate that the negativity, despite being computationally tractable, is not a satisfactory entanglement measure from the standpoint of monogamy.
\end{abstract}

\maketitle

%%%%%%%%%%%%%%%%%%%%%%%%%%%%%%%%%%%%%%%%%%%%%%%%%%%%%%%%%%%%%%%%%%%%%%%%%%%%%%%%%%%%%%%%%%%%%%%%%%%%%%%%%%%%%%

\section{Introduction}

%%%%%%%%%%%%%%%%%%%%%%%%%%%%%%%%%%%%%%%%%%%%%%%%%%%%%%%%%%%%%%%%%%%%%%%%%%%%%%%%%%%%%%%%%%%%%%%%%%%%%%%%%%%%%%

Entanglement cannot be freely shared among several parties, a fact popularly summarized by the question ``Is entanglement monogamous?''~\cite{terhal2004}. This restriction is not only of conceptual interest: monogamy is the key property that guarantees the security of quantum key distribution~\cite{pawlowski2010,tomamichel2013}, and it has found applications in areas as diverse as condensed-matter physics~\cite{brandao2013} and black-hole physics~\cite{amps2013}. Consequently, monogamy has attracted considerable attention over the past two decades~\cite{horodecki2009,zong2022,guojin2025,dong2026,wanggao2026,gaowang2026}. The first quantitative expression of this monogamy law was the Coffman--Kundu--Wootters (CKW) inequality for three qubits~\cite{ckw2000}, $C_{AB}^2+C_{AC}^2\le C_{A|BC}^2$, where $C$ denotes the concurrence and the vertical bar indicates the bipartite split across which the entanglement is measured. Its extension to arbitrarily many qubits is known~\cite{osborne2006}, and stronger variants of the CKW constraints have been explored~\cite{regula2014}, but the concurrence ceases to be monogamous beyond qubits: the totally antisymmetric three-qutrit state violates CKW~\cite{ou2007}, and already a qutrit with two qubits can do so~\cite{kim2009}. Squashed entanglement is monogamous in all dimensions~\cite{koashi2004} but is computationally intractable~\cite{huang2014}. Faithfulness---the vanishing of a measure only on separable states---is often imposed alongside additivity in no-go results~\cite{lancien2016}, although it does not by itself guarantee monogamy. A computable measure that is monogamous in every dimension would therefore be of considerable interest, and the negativity is the natural candidate.

For a bipartite state $\rho_{AB}$ the negativity, introduced by Vidal and Werner~\cite{vidalwerner2002}, is
\begin{equation}
N(\rho_{AB})=\frac{\norm{\rho^{T_A}}_1-1}{2},
\end{equation}
where $T_A$ denotes partial transposition with respect to $A$ and $\norm{\cdot}_1$ the trace norm. It is computable for every mixed state, vanishes on separable states, and equals the sum of the absolute values of the negative eigenvalues of $\rho^{T_A}$. For a tripartite state $\rho_{ABC}$ we write $N_{AB}=N(\rho_{AB})$, $N_{AC}=N(\rho_{AC})$, and $N_{A|BC}=N(\rho_{ABC})$ for the negativity across the indicated split. He and Vidal conjectured~\cite{he2015} that
\begin{equation}
N_{AB}^2+N_{AC}^2\le N_{A|BC}^2
\label{eq:sq}
\end{equation}
holds for every pure tripartite state. This was proved for three qubits~\cite{he2015,oufan2007}, for $2\otimes2\otimes 2^n$ and $2\otimes2\otimes3$~\cite{luo2015,gao2021}, and recently in all finite dimensions by Lyu~\cite{lyu2026}. Polynomial and generalized monogamy relations for the negativity, including tight constraints, have also been investigated~\cite{allen2017,yang2018,kim2018}. For mixed states Lyu derived~\cite{lyu2026}
\begin{equation}
N_{AB}^2+N_{AC}^2\le \bigl(\Ncr{A|BC}\bigr)^2 ,
\label{eq:cr}
\end{equation}
where $\Ncr{A|BC}$ is the convex-roof extension of the negativity~\cite{lee2003}, i.e.,
\[\Ncrg (\rho_{AB})=\min_{\{p_k,\ket{\psi_k}\}}\sum_k p_k N(\ket{\psi_k}),\]
where the minimum is taken over all pure-state decompositions
of $\rho_{AB}=\sum_k p_k\ket{\psi_k}\!\bra{\psi_k}$. Since $\Ncr{A|BC}\ge N_{A|BC}$, with equality on pure states, Eq.~\eqref{eq:cr} is weaker than the pure-state inequality~\eqref{eq:sq}.

Independently, Gour and Guo introduced a notion of monogamy \textit{without inequalities}~\cite{gourguo2018}: a continuous entanglement measure $E$ is said to be monogamous if it satisfies the disentangling condition
\begin{equation}\label{D}
	E(\rho_{A|BC}) = E(\rho_{AB}) \ \Longrightarrow\ E(\rho_{AC}) = 0 .
\end{equation}
For fixed finite dimensions, this is equivalent to the existence of an exponent $\alpha>0$ such that $E_{A|BC}^{\alpha}\ge E_{AB}^{\alpha}+E_{AC}^{\alpha}$ for all states~\cite{gourguo2018}. Guo and Gour proved that an entanglement monotone is monogamous on pure tripartite states whenever its associated reduced function is strictly concave on the reduced state space (see Appendix~\ref{sec:reducedfn} for the definition of the reduced function). They further showed that the convex-roof extension of such a monotone is monogamous on mixed tripartite states~\cite{guogour2019}, building on the earlier proof of monogamy for the squared entanglement of formation~\cite{bai2014}. Since negativity satisfies the strict-concavity hypothesis, its convex-roof extension $\Ncrg$ inherits monogamy in the mixed-state setting. In particular, He and Vidal~\cite{he2015} proved the pure-state disentangling theorem for negativity:
\be\label{he-vidal}
N_{AB}=N(\ket{\psi}_{A|BC})~\Longrightarrow~ N_{AC}=0.
\ee
Whether negativity itself is monogamous on mixed states, however, remains open.

In this paper we answer this question in the negative. We construct (i) three-qubit
mixed states for which the negativity violates the disentangling condition~\eqref{D},
including an exact full-rank example and a rank-three example, and (ii) an explicit
rank-two mixed state that satisfies~\eqref{D} yet violates Eq.~\eqref{eq:sq}.
We further prove a conditional monogamy statement: whenever the convexity gap
$\Ncr{A|BC}-N_{A|BC}$ vanishes, condition~\eqref{D} is restored, so every
violation of~\eqref{D} requires the gap to be strictly positive---although
positivity alone is not sufficient.

Throughout this paper we work with finite-dimensional systems. The Hilbert
space of system $X$ is denoted by $\mathcal{H}_X$, with $\dim\mathcal{H}_X=d_X$,
and $\mathcal{H}_{XY}=\mathcal{H}_X\otimes\mathcal{H}_Y$. We write $\ptr{X}$ for
the partial trace over $X$, $I_X$ (or simply $I$ when the system is clear) for
the identity operator on $X$, and $\rho^{T_X}$ for the partial transpose with
respect to $X$; a state whose partial transpose is positive semidefinite is
called PPT. For an operator $M$, $\norm{M}_1$, $\norm{M}_2$ and $\norm{M}$
denote its trace, Frobenius and operator norms, $\lambda_{\max}(M)$ its largest
eigenvalue, $\rank(M)$ its rank, and $\operatorname{supp}(M)$ and
$\operatorname{ran}(M)$ its support and range ($\operatorname{span}$ denotes
the linear span); a superscript $\mathsf{T}$ denotes matrix transpose and is
distinct from the partial transpose $T_X$. For
an entanglement measure $E$ we abbreviate $E_{XY}=E(\rho_{XY})$ and
$E_{A|BC}=E(\rho_{A|BC})$; for the negativity this gives $N_{XY}$ and
$N_{A|BC}$, while $\Ncr{XY}$, or $\Ncrg$ when the bipartition is implicit,
denotes its convex-roof extension.

%We also use the Frobenius (Hilbert--Schmidt) norm $\norm{A}_2=\sqrt{\Tr(A^\dagger A)}=\bigl(\sum_{ij}\abs{A_{ij}}^2\bigr)^{1/2}$, which appears in the Newton--Krawczyk certification of Appendix~\ref{app:data}.
\if false
\section{Preliminaries}
\label{sec:prelim}
We collect three elementary properties of the negativity used below. For a bipartite mixed state the entanglement witness form
\begin{equation}
N(\rho)=\max_{0\le P\le I}\,-\Tr\!\left(P\rho^{T_A}\right)
\end{equation}
is useful; the optimizer is the projector onto the negative eigenspace of $\rho^{T_A}$.

\begin{enumerate}
\item[(P1)] \textit{Convexity.} Since $\rho\mapsto\rho^{T_A}$ is linear and $\norm{\cdot}_1$ is convex,
\begin{equation}
N\!\left(\sum_k p_k\rho_k\right)\le\sum_k p_k N(\rho_k).
\end{equation}
\item[(P2)] \textit{Partial-trace monotonicity.} Because $\ptr{C}$ is a CPTP map and the trace norm contractive under CPTP maps, $N_{AB}\le N_{A|BC}$. Equivalently, in the dual formulation any $0\le Q\le I_{AB}$ can be lifted to $Q\otimes I_C$, giving $-\Tr(Q\rho_{AB}^{T_A})\le N_{A|BC}$.
\item[(P3)] \textit{Convex roof.} For every pure-state decomposition $\rho_{A|BC}=\sum_k p_k\ket{\psi_k}\!\bra{\psi_k}$,
\begin{equation}
N_{A|BC}\le\sum_k p_k N(\ket{\psi_k}_{A|BC}),
\end{equation}
and therefore $N_{A|BC}\le\Ncr{A|BC}$, with equality only for states whose negativity is attained by some pure-state decomposition.
\end{enumerate}

For pure states, Lyu proved the sharp inequality~\cite{lyu2026}
\begin{equation}
N_{AB}^2+N_{AC}^2\le N(\ket{\psi}_{A|BC})^2 .
\label{eq:lyu}
\end{equation}
Equality in Eq.~(\ref{eq:lyu}) implies $N_{AC}=0$ when $N_{AB}=N(\ket{\psi}_{A|BC})$; this is the pure-state disentangling theorem of He and Vidal~\cite{he2015}.
\fi

%%%%%%%%%%%%%%%%%%%%%%%%%%%%%%%%%%%%%%%%%%%%%%%%%%%%%%%%%%%%%%%%%%%%%%%%%%%%%%%%%%%%%%%%%%%%%%%%%%%%%%%%%%%%%%

\section{Counterexamples to the disentangling condition}\label{sec:rank3}

%%%%%%%%%%%%%%%%%%%%%%%%%%%%%%%%%%%%%%%%%%%%%%%%%%%%%%%%%%%%%%%%%%%%%%%%%%%%%%%%%%%%%%%%%%%%%%%%%%%%%%%%%%%%%%

Throughout this section, we work on $\mathbb{C}^2\otimes\mathbb{C}^2\otimes\mathbb{C}^2$ with the computational basis $\ket{ijk}$. We construct an explicit one-parameter family of three-qubit mixed states satisfying $N_{A|BC}=N_{AB}$ and $N_{AC}>0$ exactly, thereby violating the disentangling condition \eqref{D} for the negativity. This family includes both a rank-three state and full-rank states.

\begin{eg}\label{eg:rank3-family}
Define the unnormalized vectors $\ket{v_1}=5\ket{000}-4\ket{011}+\ket{101}+2\ket{110}$ and $\ket{v_2}=5\ket{001}+2\ket{010}-2\ket{100}+2\ket{111}$, and let $R=\ket{v_1}\!\bra{v_1}+\ket{v_2}\!\bra{v_2}+15\ket{010}\!\bra{010}$. Since the three constituent vectors are linearly independent and $\Tr R=98$, the family
\begin{equation}
    \rho(t)=\frac{R+tI_8}{98+8t},\qquad 0\leq t\leq1,
    \label{eq:exactstate}
\end{equation}
consists of three-qubit states with $\rank\rho(0)=3$ and $\rank\rho(t)=8$ for every $t>0$.
\end{eg}

Let $\ket{\xi}=(\ket{01}-2\ket{10})/\sqrt{5}$ and $K=\operatorname{span}\{\ket{\xi}\}\otimes\mathcal{H}_C$. Direct calculation gives $R^{T_A}\ket{\xi}\ket{0}=-\ket{\xi}\ket{0}$ and $R^{T_A}\ket{\xi}\ket{1}=-4\ket{\xi}\ket{1}$. On $K^\perp$, the quadratic form of $R^{T_A}$ is represented by $M_1\oplus M_2$ in the orthogonal basis $(\ket{000},\ket{110},2\ket{011}+\ket{101},\ket{001},\ket{111},2\ket{010}+\ket{100})$, where
\begin{equation*}
    M_1=
    \begin{pmatrix}
        25&-4&-50\\
        -4&4&10\\
        -50&10&105
    \end{pmatrix},
    \quad
    M_2=
    \begin{pmatrix}
        25&-4&25\\
        -4&4&-20\\
        25&-20&120
    \end{pmatrix}.
\end{equation*}
Their leading principal minors are $(25,84,320)$ and $(25,84,1580)$, respectively. Both matrices are positive definite by Sylvester's criterion. Consequently, the only negative eigenvalues of $R^{T_A}$ are $-1$ and $-4$, and its negative spectral part is $(R^{T_A})_-=\ket{\xi}\!\bra{\xi}\otimes(\ket{0}\!\bra{0}+4\ket{1}\!\bra{1})$. Since its positive spectral part is supported on $K^\perp$, the reduced positive and negative parts have orthogonal supports under $\ptr{C}$. Thus $\ptr{C}R^{T_A}$ has a unique negative eigenvalue $-5$.

On the other hand, the partially transposed $AC$ reduction of $R$ is
\begin{equation*}
    \ptr{B}R^{T_A}=
    \begin{pmatrix}
        44&0&0&-18\\
        0&41&9&0\\
        0&9&8&0\\
        -18&0&0&5
    \end{pmatrix},
\end{equation*}
whose unique negative eigenvalue is $(49-3\sqrt{313})/2$.

Since adding a multiple of the identity shifts the eigenvalues without changing their eigenspaces, the preceding spectral analysis yields, for every $t\in[0,1]$,
\begin{align}
    N_{A|BC}(\rho(t))&=N_{AB}(\rho(t))
    =\frac{5-2t}{98+8t},
    \label{eq:exactequality}\\
    N_{AC}(\rho(t))
    &=\frac{3\sqrt{313}-49-4t}{196+16t}>0.
    \label{eq:exactACbound}
\end{align}
Therefore, every state in the family \eqref{eq:exactstate} violates the disentangling condition \eqref{D}, at rank three ($t=0$) as well as at full rank ($t>0$). 
We thus obtain the following theorem.

\begin{theorem}\label{thm:neg-not-mono}
$N$ is not monogamous on mixed states.
\end{theorem}

Three remarks are in order. First, Theorem~\ref{thm:neg-not-mono} has a stronger consequence: by the equivalence theorem of~\cite{gourguo2018}, the failure of \eqref{D} on a fixed state space implies that \textit{no} exponent $\alpha>0$ can make $N^{\alpha}$ monogamous on that space: for every $\alpha$ there exists a state with $N_{A|BC}^{\alpha}<N_{AB}^{\alpha}+N_{AC}^{\alpha}$. Here the same states work for all $\alpha$: by \eqref{eq:exactequality} and \eqref{eq:exactACbound} one has $N_{A|BC}(\rho(t))=N_{AB}(\rho(t))$ and $N_{AC}(\rho(t))>0$, so $N_{A|BC}^{\alpha}<N_{AB}^{\alpha}+N_{AC}^{\alpha}$ for every $\alpha>0$, both at rank three and at full rank. The family \eqref{eq:exactstate} therefore closes the power-inequality route for negativity in $2\otimes2\otimes2$ altogether, not merely the case $\alpha=2$. Second, this does not contradict the monogamy of the convex-roof extension $\Ncrg$ established in Ref.~\cite{guogour2019}, whose disentangling condition would force $\Ncr{AC}=0$ given the equality $\Ncr{A|BC}=\Ncr{AB}$. For the states above $N_{AC}>0$ by \eqref{eq:exactACbound}---e.g.\ $N_{AC}(\rho(0))=(3\sqrt{313}-49)/196\simeq0.0208$---and hence $\Ncr{AC}>0$; the equality premise $\Ncr{A|BC}=\Ncr{AB}$ of that theorem therefore fails even though $N_{A|BC}=N_{AB}$. Third, the implication
\begin{equation}\label{N}
	N(\rho_{A|BC}) = N(\rho_{AB}) \ \Longrightarrow\ N(\rho_{AC}) = 0 ,
\end{equation}
does not guarantee that $\rho_{AC}$ is separable, since $N$ is not faithful. To see this, consider the following example.

\begin{eg}\label{eg:ppt-bound}
Let $A=A'A''$ consist of a qubit $A'$ and a qutrit $A''$, let $B$ be a qubit and $C$ a qutrit, and let $\sigma_{A''C}$ be a PPT bound entangled state on $\mathbb{C}^3\otimes\mathbb{C}^3$, e.g., the tile state $\sigma=\frac14\bigl(I_9-\sum_{i=1}^{5}\ket{t_i}\!\bra{t_i}\bigr)$ constructed from the unextendible product basis $\{\ket{t_i}\}_{i=1}^5$ of Ref.~\cite{bennett1999}. Consider the rank-four state
\begin{equation}
	\varrho_{ABC}=\ket{\Phi^+}\!\bra{\Phi^+}_{A'B}\otimes\sigma_{A''C} ,
	\label{eq:pptcex}
\end{equation}
where $\ket{\Phi^+}=(\ket{00}+\ket{11})/\sqrt{2}$.

Since the partial transpose factorizes over the tensor factors on which it acts, $\varrho^{T_A}=(\ket{\Phi^+}\!\bra{\Phi^+})^{T_{A'}}\otimes\sigma^{T_{A''}}$ with $\sigma^{T_{A''}}\ge0$, and multiplicativity of the trace norm gives $N_{A|BC}=1/2$. The reduction $\varrho_{AB}=\ket{\Phi^+}\!\bra{\Phi^+}_{A'B}\otimes\sigma_{A''}$ likewise has $N_{AB}=1/2$, so the premise of~\eqref{N} holds with the strictly positive common value $1/2$. Yet $\varrho_{AC}=\frac{I_2}{2}\otimes\sigma_{A''C}$ is PPT across $A|C$, hence $N_{AC}=0$ in accordance with~\eqref{N}, while it remains entangled: if $\varrho_{AC}$ were separable, its projection $(\bra{0}_{A'}\otimes I)\varrho_{AC}(\ket{0}_{A'}\otimes I)\propto\sigma_{A''C}$ would be separable as well, contradicting the bound entanglement of $\sigma$. Thus the conclusion of~\eqref{N} cannot in general be upgraded from $N_{AC}=0$ to separability of $\rho_{AC}$: the vanishing negativity certifies the PPT property only, which is precisely the content of the non-faithfulness of $N$. (The simpler choice $\varrho=\sigma_{AC}\otimes\ket{0}\!\bra{0}_B$ makes the same point with the trivial equality $N_{A|BC}=N_{AB}=0$.)
\end{eg}

The non-monogamy established above is unaffected by this caveat: in those examples, $N_{AC}>0$ already signals non-PPT entanglement of $\rho_{AC}$.

Going further, all states constructed above have rank at least three, and it is natural to ask whether \eqref{D} can fail already at rank two. As shown in Appendix~\ref{sec:rank2mono}, it cannot: for any rank-two state on $\mathbb{C}^2\otimes\mathbb{C}^2\otimes\mathbb{C}^d$ with finite $d$, the equality $N_{A|BC}=N_{AB}>0$ forces $\rho_{ABC}$ to be a convex combination of two pure states product across $AB|C$ (Proposition~\ref{prop:rank2-structure}), whence $N_{AC}=0$; the case $N_{AB}=0$ is covered by partial-trace monotonicity. Thus \eqref{D} holds throughout the rank-two sector, and the minimum rank of a three-qubit violation of the disentangling condition is exactly three. This contrast is important for what follows: the validity of the disentangling condition at rank two does not protect the monogamy inequality of the squared-negativity~\eqref{eq:sq}, which fails already for rank-two mixed states, as we now show.

%%%%%%%%%%%%%%%%%%%%%%%%%%%%%%%%%%%%%%%%%%%%%%%%%%%%%%%%%%%%%%%%%%%%%%%%%%%%%%%%
\section{A rank-two counterexample to monogamy of the squared-negativity}
\label{sec:rank2}
%%%%%%%%%%%%%%%%%%%%%%%%%%%%%%%%%%%%%%%%%%%%%%%%%%%%%%%%%%%%%%%%%%%%%%%%%%%%%%%%

Rank-two tripartite states on $\mathbb{C}^2\otimes\mathbb{C}^2\otimes\mathbb{C}^d$ satisfy the disentangling condition~\eqref{D} (Appendix~\ref{sec:rank2mono}), but need not satisfy the monogamy inequality of the squared-negativity~\eqref{eq:sq}. We establish the violation of~\eqref{eq:sq} on mixed states with the following exact counterexample.

\begin{eg}\label{eg:rank2-sq}
Consider the orthonormal states
\begin{equation*}
    \begin{aligned}
        \ket{\phi_1}&=\frac{1}{\sqrt{6}}(2\ket{000}+\ket{101}+\ket{110}),\\
        \ket{\phi_2}&=\frac{1}{\sqrt{6}}(2\ket{111}+\ket{010}+\ket{001}),
    \end{aligned}
\end{equation*}
and define
\begin{equation}
    \varrho=\frac12\ket{\phi_1}\!\bra{\phi_1}
    +\frac12\ket{\phi_2}\!\bra{\phi_2}.
    \label{eq:rank2counterexample}
\end{equation}
By construction, $\varrho$ is a normalized state of rank two. Moreover, it is invariant under the exchange of $B$ and $C$.

In the reordered computational basis $(\ket{000},\ket{011},\ket{101},\ket{110},\ket{111},\ket{100},\ket{010},\ket{001})$, the operator $12\varrho^{T_A}$ takes the block-diagonal form $M\oplus M$, where
\begin{equation*}
    M=
    \begin{pmatrix}
        4&0&0&0\\
        0&0&2&2\\
        0&2&1&1\\
        0&2&1&1
    \end{pmatrix}.
\end{equation*}
The eigenvalues of $M$ are $-2,0,4,4$. Thus $\varrho^{T_A}$ has exactly two negative eigenvalues, both equal to $-1/6$, yielding $N_{A|BC}=1/3$. On the other hand,
\begin{equation*}
    \varrho_{AB}^{T_A}=\varrho_{AC}^{T_A}
    =\frac1{12}
    \begin{pmatrix}
        5&0&0&0\\
        0&1&4&0\\
        0&4&1&0\\
        0&0&0&5
    \end{pmatrix},
\end{equation*}
whose unique negative eigenvalue is $-1/4$. Consequently,
\begin{equation}
    N_{A|BC}=\frac13,\qquad N_{AB}=N_{AC}=\frac14,
    \label{eq:rank2negativities}
\end{equation}
and hence
\begin{equation}
    N_{AB}^2+N_{AC}^2-N_{A|BC}^2=\frac1{72}>0.
\end{equation}
This is an exact violation of Eq.~\eqref{eq:sq} at rank two. Note that the state~\eqref{eq:rank2counterexample} does not violate the disentangling condition~\eqref{D}, since $N_{A|BC}>N_{AB}$.

%The violation originates from the different convexity losses across the three bipartitions. Each pure component has Schmidt coefficients $\sqrt{2/3}$ and $\sqrt{1/3}$ across $A|BC$, giving $N(\ket{\phi_k}_{A|BC})=\sqrt{2}/3$. For the reduced states $\rho_{AB}^{(k)}=\ptr{C}\ket{\phi_k}\!\bra{\phi_k}$ and $\rho_{AC}^{(k)}=\ptr{B}\ket{\phi_k}\!\bra{\phi_k}$, one obtains $N(\rho_{AB}^{(k)})=N(\rho_{AC}^{(k)})=(\sqrt{17}-1)/12$. The corresponding convexity losses are therefore
%\begin{equation}
 %   \Delta_{A|BC}=\frac{\sqrt2-1}{3},\qquad
%    \Delta_{AB}=\Delta_{AC}=\frac{\sqrt{17}-4}{12}.
%\end{equation}
%The convexity loss across $A|BC$ is more than an order of magnitude larger than those across $AB$ and $AC$. This explains why the convex-roof quantity %$\Ncr{A|BC}$ in Eq.~\eqref{eq:cr} cannot generally be replaced by the standard negativity $N_{A|BC}$.

More generally, for the state~\eqref{eq:rank2counterexample}, the power-monogamy inequality holds if and only if $\alpha\geq\alpha_*=\ln2/\ln(4/3)\simeq2.4094$. Thus this state violates the power-monogamy inequality for every $0<\alpha<\alpha_*$, including the case $\alpha=2$.
\end{eg}

This establishes the following.

\begin{theorem}\label{thm:sq-fails-rank2}
The monogamy inequality of the squared-negativity~\eqref{eq:sq} fails on mixed states even though these states obey the disentangling condition~\eqref{D}.
\end{theorem}

Note here that, The monogamy inequality of the squared-negativity~\eqref{eq:sq} for pure states is not equivalent to the monogamy of convex-roof extended negativity (CREN) for pure states, which means 
\be
\left( N^{{\rm cr}}_{AB}\right) ^\alpha +\left( N^{{\rm cr}}_{AC}\right)^\alpha \leq \left( N^{{\rm cr}}_{A|BC}\right)^\alpha
\ee 
for some $\alpha>0$. These two inequalities are all different from Eq.~\eqref{eq:cr} since $N\leq N^{{\rm cr}}$ and $N<N^{{\rm cr}}$ in general.
For convenience, Table~\ref{tab:nonmono} lists the entanglement measures known to be non-monogamous (see Appendix~\ref{sec:nonmono}).

%%%%%%%%%%%%%%%%%%%%%%%%%%%%%%%%%%%%%%%%%%%%%%%%%%%%%%%%%%%%%%%%%%%%%%%%%%%%%%%%%%%%%%%%%%%%%%%%%%%%%%%%%%%%%%

\section{A conditional disentangling condition}

%%%%%%%%%%%%%%%%%%%%%%%%%%%%%%%%%%%%%%%%%%%%%%%%%%%%%%%%%%%%%%%%%%%%%%%%%%%%%%%%%%%%%%%%%%%%%%%%%%%%%%%%%%%%%%

The counterexamples above concern the negativity evaluated on the mixed state
$\rho_{ABC}$ itself, whereas the known mixed-state monogamy
result~\cite{guogour2019} is formulated for the convex roof $\Ncrg$. The roof
is defined through pure-state decompositions, so the pure-state disentangling
theorem~\eqref{he-vidal} bears on each component; for $N$ itself, which is
evaluated on $\rho_{ABC}$ directly, this decomposition argument is unavailable.
The two quantities differ by the convexity gap
$\Ncr{A|BC}-N_{A|BC}\ge0$. It is therefore natural to ask under what condition
on this gap the disentangling condition~\eqref{D} is recovered for $N$, whether
such a condition is also necessary, and which states make the gap vanish. We
address these three questions in turn.

\begin{proposition}\label{prop:gap}
Let $\rho_{ABC}$ be a mixed state such that
$N_{A|BC}=\Ncr{A|BC}=N_{AB}$.
Then $N_{AC}=0$; in particular $\rho_{AC}$ is PPT, and separable whenever $d_A d_C\le6$.
\end{proposition}

\begin{proof}
Suppose that $\Ncr{A|BC}=\sum_k p_k N(\ket{\psi_k}_{A|BC})$ for some pure-state decomposition $\rho_{ABC}=\sum_k p_k\ket{\psi_k}\!\bra{\psi_k}$. Set $\rho_{AB}^{(k)}=\ptr{C}\ket{\psi_k}\!\bra{\psi_k}$ and $\rho_{AC}^{(k)}=\ptr{B}\ket{\psi_k}\!\bra{\psi_k}$. Linearity of the partial trace gives $\rho_{AB}=\sum_k p_k\rho_{AB}^{(k)}$ and $\rho_{AC}=\sum_k p_k\rho_{AC}^{(k)}$. We then have
\beax
N_{AB}&\le&\sum_k p_k N(\rho_{AB}^{(k)})
\le\sum_k p_k N(\ket{\psi_k}_{A|BC})\\
&=&\Ncr{A|BC}=N_{A|BC}=N_{AB}.
\eeax
The chain closes, so each inequality is an equality. Since $d_k:=N(\ket{\psi_k}_{A|BC})-N(\rho_{AB}^{(k)})\ge0$ and $\sum_k p_k d_k=0$ with $p_k\ge0$, we have $d_k=0$ for all $k$ with $p_k>0$, i.e.
\begin{equation}
N(\rho_{AB}^{(k)})=N(\ket{\psi_k}_{A|BC}).
\label{eq:componenteq}
\end{equation}
Applying the pure-state disentangling theorem Eq.~(\ref{he-vidal}) to each $\ket{\psi_k}$ with $p_k>0$, whose premise is met by Eq.~(\ref{eq:componenteq}), yields
\begin{equation}
N(\rho_{AC}^{(k)})=0\qquad\text{for every }k\text{ with }p_k>0 .
\end{equation} Convexity of the trace norm, and hence of the negativity, then gives $0\le N_{AC}\le\sum_k p_k N(\rho_{AC}^{(k)})=0$.
\end{proof}

%%%%%%%%%%%%%%%%%%%%%%%%%%%%%%%%%%%%%%%%%%%%%%%%%%%%%%%%%%%%%%%%%%%%%%%%%%%%%%%%%%%%%%%%%%%%%%%%%%%%%%%%%%%%%%
%\subsection{A vanishing gap is sufficient but not necessary for \eqref{D}}
%\label{sec:gapnotnecessary}
%%%%%%%%%%%%%%%%%%%%%%%%%%%%%%%%%%%%%%%%%%%%%%%%%%%%%%%%%%%%%%%%%%%%%%%%%%%%%%%%%%%%%%%%%%%%%%%%%%%%%%%%%%%%%%

Proposition~\ref{prop:gap} shows that closing the convexity gap, $\Ncr{A|BC}=N_{A|BC}$, suffices for \eqref{D}. It is natural to ask whether the converse holds, so that closing the gap would be \textit{necessary and sufficient} for the disentangling condition. It does not, as the following example shows.

\begin{eg}\label{eg:gapcex}
Consider the rank-two two-qubit state
\begin{equation}
\rho_{AB}=\tfrac12\ket{\Phi^+}\!\bra{\Phi^+}+\tfrac12\ket{01}\!\bra{01},
\label{eq:gapcex}
\end{equation}
and set $\rho_{ABC}=\rho_{AB}\otimes\ket{0}\!\bra{0}_C$, which is also of rank two. The partial transpose $\rho_{AB}^{T_A}$ has eigenvalues $\{(1-\sqrt2)/4,(1+\sqrt2)/4,1/4,1/4\}$, so $N_{AB}=(\sqrt2-1)/4$. Because the $C$ system is pure and uncorrelated, $N_{A|BC}=N_{AB}$ and $\rho_{AC}=\rho_A\otimes\ket{0}\!\bra{0}$ gives $N_{AC}=0$; the conclusion of \eqref{D} holds. On the other hand $\rho_{AB}$ in Eq.~(\ref{eq:gapcex}) is an $X$ state with concurrence $C_{AB}=2\abs{(\rho_{AB})_{14}}=1/2$, and on two qubits $\Ncr{AB}=C_{AB}/2$~\cite{vidalwerner2002,wootters1998,ckw2000}. Since every pure decomposition of $\rho_{ABC}$ must factor as $\ket{\phi_k}_{AB}\ket{0}_C$, we get $\Ncr{A|BC}=\Ncr{AB}=1/4$ and therefore
\begin{equation}
\Ncr{A|BC}-N_{A|BC}=\frac{2-\sqrt2}{4}\simeq0.1464>0 .
\end{equation}
Thus \eqref{D} can hold with a strictly positive gap, so closing the gap is sufficient but \textit{not} necessary for the disentangling condition.
\end{eg}

%This also settles the rank-two question from the gap perspective. The conjecture asserts that every rank-two three-qubit state obeys \eqref{D}; the state above is of rank two and obeys \eqref{D}, but through the product structure $\rho_{AB}\otimes\rho_C$ rather than through a vanishing gap. Hence the gap criterion of Proposition~\ref{prop:gap} cannot certify the conjecture: it is sufficient but too strong to be necessary. A proof of the conjecture must control the negative eigenspace of $\rho^{T_A}$ directly, as in the trace-norm reduction of Sec.~\ref{sec:rank2mono}, rather than appeal to the closure of the convexity gap.

%%%%%%%%%%%%%%%%%%%%%%%%%%%%%%%%%%%%%%%%%%%%%%%%%%%%%%%%%%%%%%%%%%%%%%%%%%%%%%%%%%%%%%%%%%%%%%%%%%%%%%%%%%%%%%
%\subsection{Structure of states with a vanishing gap}
%\label{sec:gapstructure}
%%%%%%%%%%%%%%%%%%%%%%%%%%%%%%%%%%%%%%%%%%%%%%%%%%%%%%%%%%%%%%%%%%%%%%%%%%%%%%%%%%%%%%%%%%%%%%%%%%%%%%%%%%%%%%

The contrapositive of Proposition~\ref{prop:gap} only says that a violation of \eqref{D} forces a positive gap, not the reverse. We now characterize exactly which states attain $\Ncr{A|BC}=N_{A|BC}$. The answer is structural: it concerns the Jordan decomposition of each pure component under partial transposition.

\begin{proposition}%[Structure of the gapless sector]
\label{prop:gapstruct}
Let $\rho_{AB}$ be bipartite and write, for any pure decomposition $\rho=\sum_k p_k\ket{\psi_k}\!\bra{\psi_k}$, the Jordan decomposition of each component as
\begin{equation}
\ket{\psi_k}\!\bra{\psi_k}^{T_A}=P_k-M_k,\quad P_k,M_k\ge0, P_kM_k=0 ,
\end{equation}
so that $\Tr P_k=1+N_k$ and $\Tr M_k=N_k$ with $N_k:=N(\ket{\psi_k}_{A|B})$. Then $\Ncr{A|B}=N_{A|B}$ if and only if there exists a decomposition with
\begin{equation}
\Tr(P_kM_l)=0\qquad\text{for all }k,l\text{ with }p_k,p_l>0 .
\label{eq:gapstruct}
\end{equation}
\end{proposition}

\begin{proof}
For every decomposition,
\begin{align*}
N(\rho)&=\tfrac12\bigl(\norm{\textstyle\sum_k p_k(P_k-M_k)}_1-1\bigr)\\
&\le\tfrac12\bigl(\norm{\textstyle\sum_k p_kP_k}_1
+\norm{\textstyle\sum_k p_kM_k}_1-1\bigr)\\
&=\tfrac12\Bigl[(1+\textstyle\sum_kp_kN_k)
+\textstyle\sum_kp_kN_k-1\Bigr]
=\sum_k p_kN_k ,
\end{align*}
using $\norm{A+B}_1\le\norm{A}_1+\norm{B}_1$ and that both $\sum_kp_kP_k$ and $\sum_kp_kM_k$ are positive. For two positive semidefinite operators $A$ and $B$, the equality $\|A-B\|_1=\|A\|_1+\|B\|_1$ holds if and only if $AB=0$, i.e., their supports are orthogonal. Hence equality in the chain holds iff
$\bigl(\sum_kp_kP_k\bigr)\bigl(\sum_lp_lM_l\bigr)=0$, which is equivalent to Eq.~(\ref{eq:gapstruct}) because each $p_kp_l\Tr(P_kM_l)$ is nonnegative.

The convex-roof infimum is attained by compactness, so $N=\Ncrg$ can hold only for a decomposition satisfying Eq.~(\ref{eq:gapstruct}). Conversely Eq.~(\ref{eq:gapstruct}) makes the chain an equality, giving $N=\sum_kp_kN_k\ge\Ncrg\ge N$.
\end{proof}

%%%%%%%%%%%%%%%%%%%%%%%%%%%%%%%%%%%%%%%%%%%%%%%%%%%%%%%%%%%%%%%%%%%%%%%%%%%%%%%%%%%%%%%%%%%%%%%%%%%%%%%%%%%%%%

\section{Discussion and conclusion}

%%%%%%%%%%%%%%%%%%%%%%%%%%%%%%%%%%%%%%%%%%%%%%%%%%%%%%%%%%%%%%%%%%%%%%%%%%%%%%%%%%%%%%%%%%%%%%%%%%%%%%%%%%%%%%

We have shown, by exact examples, that the negativity, unlike its convex-roof
extension, is not monogamous on mixed tripartite states. We have also exhibited
a rank-two mixed state that violates the monogamy
inequality of the squared-negativity~\eqref{eq:sq} even though it satisfies the disentangling
condition~\eqref{D}. Together, these results answer the open question of
whether the negativity is monogamous on mixed states in the negative, and show
that the convex roof cannot be dispensed with in the mixed-state monogamy
relation~\eqref{eq:cr}. Monogamy is an inherent feature of
quantum entanglement with no classical analogue; the failure of $N$ to obey it
on mixed states therefore shows that the negativity is not a satisfactory
entanglement measure despite being efficiently computable for every mixed state.

Since $N$ is not faithful while $\Ncrg$ is faithful
and monogamous, one might suspect that faithfulness is necessary for monogamy.
But this is not so: the convex-roof $G$-concurrence satisfies the disentangling
condition although it is not faithful~\cite{gourguo2018} (see
Appendix~\ref{sec:faithful} for details).

Several questions remain. A quantitative bound linking the entanglement of the $AC$ reduction to the gap between the two negativities would, if established, settle the conjecture stated in Appendix~\ref{sec:rank2mono} in the dimensions concerned; our numerical data (Tables~\ref{tab:rank2delta} and \ref{tab:highdim}) are consistent with such a bound in the qubit case, but the argument is qubit specific. It would also be interesting to determine whether a monogamy exponent exists when the convexity gap is symmetry-constrained, and how the smallest rank of failure scales with local dimension. Progress on either would bear directly on the search for a measure that is faithful, computationally accessible, and monogamous.

\begin{acknowledgments}
This work is supported by the National Natural Science Foundation of China under Grant No.~12471434, the Program for Young Talents of Science and Technology in Universities of Inner Mongolia Autonomous Region under Grant No. NJYT25010, the High-Level Talent Research Start-up Fund of Inner Mongolia University under Grant No. 10000-A260015/501, and the Inner Mongolia Autonomous Region Science and Technology Plan Projects under Grant Nos. 2025KYPT0098 and 2026KYPT0006. %F. H. is supported by the Natural Science Foundation of Inner Mongolia under Grant No. 2026MS0238 and the Inner Mongolia Autonomous Region Science and Technology Plan Projects under Grant Nos. 2025KYPT0098 and 2026KYPT0006. %S. D. is supported by the National Natural Science Foundation of China under Grant No.~12271452.
\end{acknowledgments}

\appendix

%%%%%%%%%%%%%%%%%%%%%%%%%%%%%%%%%%%%%%%%%%%%%%%%%%%%%%%%%%%%%%%%%%%%%%%%%%%%%%%%%%%%%%%%%%%%%%%%%%%%%%%%%%%%%%
\section{Reduced functions and convex roofs}\label{sec:reducedfn}
%%%%%%%%%%%%%%%%%%%%%%%%%%%%%%%%%%%%%%%%%%%%%%%%%%%%%%%%%%%%%%%%%%%%%%%%%%%%%%%%%%%%%%%%%%%%%%%%%%%%%%%%%%%%%%

Let $\mathcal{S}_{AB}$ denote the set of all density operators on
$\mathcal{H}_A\otimes\mathcal{H}_B$ and $\mathcal{S}_A$ the set of density
operators on $\mathcal{H}_A$. For a bipartite entanglement measure $E$ on
$\mathcal{S}_{AB}$, a nonnegative function $h:\mathcal{S}_A\to\mathbb{R}^+$
is called the \textit{reduced function} of $E$ if
\be
h(\rho_A)=E(\ket{\psi}\!\bra{\psi}_{AB}),\qquad \rho_A=\ptr{B}\ket{\psi}\!\bra{\psi}_{AB},
\ee
whenever $E$ is evaluated on a pure state~\cite{guo2023,guojin2025}. Every reduced function is invariant under local unitaries, $h(U\rho_A U^\dagger)=h(\rho_A)$. The convex-roof extension is
\[
E^{\mathrm{cr}}(\rho_{AB})=\min_{\{p_j,\ket{\psi_j}\}}\sum_j p_j E(\ket{\psi_j}\!\bra{\psi_j}_{AB}),
\]
where the minimum runs over all pure-state decompositions $\rho_{AB}=\sum_j p_j\ket{\psi_j}\!\bra{\psi_j}$. This is the convex-roof construction~\cite{uhlmann1998,vidal2000}, used here to extend pure-state entanglement measures to mixed states. For the negativity the reduced function is
\be
h_N(\rho_A)=\tfrac12\bigl[(\Tr\sqrt{\rho_A})^2-1\bigr],
\ee
which is strictly concave~\cite{guogour2019,guojin2025} even though $N$ itself is not a convex roof.

%%%%%%%%%%%%%%%%%%%%%%%%%%%%%%%%%%%%%%%%%%%%%%%%%%%%%%%%%%%%%%%%%%%%%%%%%%%%%%%%
\section{Monogamy in the rank-two sector}
\label{sec:rank2mono}
%%%%%%%%%%%%%%%%%%%%%%%%%%%%%%%%%%%%%%%%%%%%%%%%%%%%%%%%%%%%%%%%%%%%%%%%%%%%%%%%

The exact rank-two state of Sec.~\ref{sec:rank2} violates the monogamy inequality of the squared-negativity~\eqref{eq:sq}, whereas the rank-three state $\rho(0)$ of Sec.~\ref{sec:rank3} violates the disentangling condition~\eqref{D}. We establish that the disentangling condition cannot fail at rank two when $d_A=d_B=2$, irrespective of the finite dimension of $C$. We then investigate the quantitative behavior near the equality locus and explore higher local dimensions.

\subsection{A structural result for rank-two states}

\begin{proposition}\label{prop:rank2-structure}
    Let $\rho_{ABC}$ be a rank-two state on $\mathbb{C}^2\otimes\mathbb{C}^2\otimes\mathbb{C}^d$, where $d$ is finite. If $N_{A|BC}=N_{AB}>0$, then $\rho_{ABC}$ is separable across the bipartition $AB|C$. More precisely, there exist normalized pure states $|\phi_1\rangle,|\phi_2\rangle\in\mathcal{H}_{AB}$, $|c_1\rangle,|c_2\rangle\in\mathcal{H}_C$, and $p\in(0,1)$ such that
    \begin{equation}
        \begin{aligned}
            \rho_{ABC}={}&p|\phi_1\rangle\langle\phi_1|_{AB}\otimes|c_1\rangle\langle c_1|_C\\
            &+(1-p)|\phi_2\rangle\langle\phi_2|_{AB}\otimes|c_2\rangle\langle c_2|_C.
        \end{aligned}
        \label{eq:rank2-decomposition}
    \end{equation}
    Consequently, $\operatorname{rank}(\rho_C)\leq2$ and $N_{AC}=N_{BC}=N_{C|AB}=0$.
\end{proposition}

\begin{proof}
    Let $X=\rho_{ABC}^{T_A}=X_+-X_-$ be the Jordan decomposition of $X$, where $X_\pm\geq0$ and $X_+X_-=0$. Since $\ptr{C}$ is positive and trace preserving,
    \begin{equation*}
        %\begin{aligned}
            \norm{\ptr{C}X}_1
            \leq\norm{\ptr{C}X_+}_1+\norm{\ptr{C}X_-}_1
            =\norm{X}_1,
       % \end{aligned}
    \end{equation*}
    with equality if and only if $\ptr{C}X_+$ and $\ptr{C}X_-$ have orthogonal supports. Thus,
    \begin{equation}
        N_{A|BC}=N_{AB}\quad\Longleftrightarrow\quad
        (\ptr{C}X_+)(\ptr{C}X_-)=0.
        \label{eq:orth}
    \end{equation}
    Since the partial transpose of an entangled two-qubit state has exactly one negative eigenvalue and is nonnegative on product vectors, there exists a normalized entangled vector $|\xi\rangle$ such that $\operatorname{supp}(\ptr{C}X_-)=\operatorname{span}\{|\xi\rangle\}$. By positivity and Eq.~\eqref{eq:orth}, we have $X_-=|\xi\rangle\langle\xi|\otimes Q$ and $X_+(|\xi\rangle\otimes I_C)=0$ for some nonzero $Q\geq0$. Consequently, $X(|\xi\rangle\otimes I_C)=-|\xi\rangle\otimes Q$. Up to local unitary transformations, we may assume $|\xi\rangle=(|01\rangle-r|10\rangle)/\sqrt{1+r^2}$ with $r>0$.

    Since $\rho_{ABC}$ has rank two, write $\rho_{ABC}=GG^\dagger$, where $G=(U^{\mathsf T},V^{\mathsf T},W^{\mathsf T},T^{\mathsf T})^{\mathsf T}$ with $U,V,W,T$ complex $d\times2$ matrices. Expanding the preceding operator equation yields
    \begin{equation}
        \begin{aligned}
            UV^\dagger&=rWU^\dagger,\\
            VT^\dagger&=rTW^\dagger,\\
            VV^\dagger+Q&=rTU^\dagger,\\
            WW^\dagger+Q&=r^{-1}UT^\dagger.
        \end{aligned}
        \label{eq:structural-gram}
    \end{equation}
    In particular, $H:=TU^\dagger=UT^\dagger\geq0$ is nonzero, and $\operatorname{ran}(V),\operatorname{ran}(W)\subseteq\operatorname{ran}(H)\subseteq\operatorname{ran}(U)\cap\operatorname{ran}(T)$.

    If $\operatorname{rank}(H)=2$, then $\operatorname{ran}(U)=\operatorname{ran}(T)=\operatorname{ran}(H)$. If $\operatorname{rank}(H)=1$, at least one of $U$ and $T$ has rank one, since otherwise $TU^\dagger$ would have rank two. Its range therefore coincides with $\operatorname{ran}(H)$ and is contained in the range of the other block. In either case, all four Gram blocks are supported on a common subspace of dimension at most two. Hence $\operatorname{rank}(\rho_C)\leq2$, and we may restrict the remaining analysis to $d=2$, embedding the local support if necessary.

    Suppose first that at least one of $U$ and $T$ is invertible. By simultaneous local bit flips on $A$ and $B$ (replacing $r$ by $r^{-1}$), if necessary, we may assume that $U$ is invertible. Applying the invertible local filter $U^{-1}$ on subsystem $C$, which preserves the Gram relations with $Q$ replaced by $U^{-1}Q(U^{-1})^\dagger$, we may assume that $U=I_2$. Retaining the notation for the transformed blocks, Eq.~\eqref{eq:structural-gram} gives $V=rW^\dagger$, $T=T^\dagger\geq0$, $[W,T]=0$, and
    \begin{equation*}
        \begin{aligned}
            r^2W^\dagger W+Q&=rT,\\
            WW^\dagger+Q&=r^{-1}T.
        \end{aligned}
    \end{equation*}
    Subtracting $r^2$ times the trace of the second equation from the trace of the first yields $(r^2-1)\operatorname{Tr}Q=0$. Since $Q\geq0$ is nonzero, we must have $r=1$, and hence $W^\dagger W=WW^\dagger$. Thus $W$ and $T$ are commuting normal matrices and are simultaneously unitarily diagonalizable. Using a local unitary on $C$ and the right-unitary freedom of the Gram factorization, all four Gram blocks can therefore be diagonalized simultaneously. The resulting Gram matrix has two columns that are product vectors across $AB|C$. Reversing the invertible local transformations and normalizing the two terms yields Eq.~\eqref{eq:rank2-decomposition}.

    Suppose now that both $U$ and $T$ are singular. Since $H=TU^\dagger=UT^\dagger\neq0$, we have $\operatorname{rank}(U)=\operatorname{rank}(T)=\operatorname{rank}(H)=1$. By Eq.~\eqref{eq:structural-gram}, all four Gram blocks have their ranges contained in the same one-dimensional subspace of $\mathcal{H}_C$. Consequently, $\rho_{ABC}=\rho_{AB}\otimes|c\rangle\langle c|_C$ for some normalized $|c\rangle$. Since $\rho_{AB}$ has rank two, its spectral decomposition yields Eq.~\eqref{eq:rank2-decomposition}.

    In both cases, $\rho_{ABC}$ is a convex combination of two pure states that are product across $AB|C$. Both terms have strictly positive weights because $\rho_{ABC}$ has rank two. Consequently, $N_{AC}=N_{BC}=N_{C|AB}=0$.
\end{proof}

The proof yields a further restriction: if $\rank\rho_C=2$, at least one of $U$ and $T$ is invertible after the support reduction, and the trace identity forces $r=1$. Thus the unique negative eigenvector of $\rho_{AB}^{T_A}$ is maximally entangled.

The positive common value in Proposition~\ref{prop:rank2-structure} is essential for the structural conclusion. For example, the rank-two state $(I_A/2)\otimes\ket{\Phi^+}\!\bra{\Phi^+}_{BC}$ satisfies $N_{A|BC}=N_{AB}=N_{AC}=0$, but $N_{BC}=N_{C|AB}=1/2$. Nevertheless, whenever $N_{A|BC}=0$, partial-trace monotonicity gives $N_{AC}=0$. Hence every rank-two state on $\mathbb{C}^2\otimes\mathbb{C}^2\otimes\mathbb{C}^d$ satisfies \eqref{D}. Together with the pure-state disentangling theorem~\cite{he2015,lyu2026} and the exact rank-three counterexample in Sec.~\ref{sec:rank3}, this establishes that the minimum rank of a three-qubit violation of \eqref{D} is exactly three.

Simple equality examples are provided by
\begin{equation}
    \rho=\rho_{AB}\otimes\rho_C,\qquad \rank\rho_{AB}\rank\rho_C=2.
    \label{eq:prod}
\end{equation}
Indeed, multiplicativity of the trace norm gives $N_{A|BC}=N_{AB}$, and $\rho_{AC}=\rho_A\otimes\rho_C$ is separable. The positive-equality cases in this family include an entangled rank-two $\rho_{AB}$ tensored with a pure $\rho_C$, and an entangled pure $\rho_{AB}$ tensored with a rank-two $\rho_C$.

\subsection{Numerical behavior near the equality locus}

To examine the quantitative behavior beyond Proposition~\ref{prop:rank2-structure}, let $\rho=p\ket{\psi_1}\!\bra{\psi_1}+(1-p)\ket{\psi_2}\!\bra{\psi_2}$, where $p\in(0,1)$ and the two three-qubit vectors are normalized and linearly independent. Setting $\Delta:=N_{A|BC}-N_{AB}\geq0$, we minimize $\Delta$ with a penalty steering $N_{AC}$ toward a target $t$, using Powell's method with 20 random starts per target.

Table~\ref{tab:rank2delta} reports the smallest values found. These increase with the listed target values, while unconstrained minimization reaches $\Delta\simeq10^{-15}$ with $N_{AC}=0$ to numerical precision. A scan of 20000 random states finds no instance with $\Delta<0.01$ and $N_{AC}>0.01$. These observations are consistent with the theorem, but the penalty search does not certify global constrained minima. The exact rank-two counterexample in Sec.~\ref{sec:rank2}, by contrast, has $\Delta=1/12$ and $N_{AC}=1/4$.

\begin{table}
    \caption{Smallest values of $\Delta=N_{A|BC}-N_{AB}$ obtained numerically for rank-two three-qubit states, using a penalty steering $N_{AC}$ toward the target $t$. Each optimization uses 20 random starts. The last row corresponds to unconstrained minimization.}
    \label{tab:rank2delta}
    \begin{ruledtabular}
        \begin{tabular}{ccc}
            $t$ & Smallest $\Delta$ found & Attained $N_{AC}$\\
            \hline
            0.01 & $8.2\times10^{-5}$ & 0.00989\\
            0.02 & $4.95\times10^{-4}$ & 0.01968\\
            0.05 & $3.70\times10^{-3}$ & 0.04932\\
            Unconstrained & $1.1\times10^{-15}$ & 0
        \end{tabular}
    \end{ruledtabular}
\end{table}

The results motivate the question of whether a uniform constant $c>0$ exists such that $\Delta\geq cN_{AC}^2$ throughout the rank-two sector for fixed local dimensions. Such a quadratic bound would strengthen the qualitative implication $\Delta=0\Rightarrow N_{AC}=0$, but the numerical results alone do not establish it.

\subsection{Higher local dimensions}
\label{sec:highdim}

The trace-norm equality condition~\eqref{eq:orth} is dimension-independent, but the proof of Proposition~\ref{prop:rank2-structure} relies on the one-dimensional negative eigenspace of $\rho_{AB}^{T_A}$ for an entangled two-qubit reduction. This property need not hold when either $d_A$ or $d_B$ exceeds two. A second structural distinction concerns the negative inertia index $n_-(X)$. For a pure state of Schmidt rank $r$ across $A|BC$, the nonzero eigenvalues of its partial transpose are $\lambda_i$ and $\pm\sqrt{\lambda_i\lambda_j}$ ($i<j$), where $\lambda_i$ are the squared Schmidt coefficients. Thus the negative inertia index is $r(r-1)/2$. By subadditivity, a rank-two state satisfies $n_-(X)\leq d_A(d_A-1)$ for $X=\rho^{T_A}$. The bound is two for $d_A=2$ and six for $d_A=3$. Neither this count nor Eq.~\eqref{eq:orth} alone provides the required higher-dimensional structural reduction.

We evaluate negativity from the negative eigenvalues of the partial transpose, validating the routine on GHZ states and Bell states tensored with a pure third subsystem. We use the same two-component parametrization and penalty optimization as in Table~\ref{tab:rank2delta}, allowing both normalized vectors to range over the full local dimensions. The results are reported in Table~\ref{tab:highdim}.

\begin{table}
    \caption{Minimization of $\Delta=N_{A|BC}-N_{AB}$ over rank-two states on $d_A\otimes d_B\otimes d_C$, with a penalty steering $N_{AC}$ toward $t$. Entries are the smallest values found over 20 random starts. The three-qubit benchmark obtained with the same routine is reported in Table~\ref{tab:rank2delta}; its entries are of the same order as those below. The identical entries in the first two rows are not a duplication error: the penalty minimizers typically collapse onto states embedded in $2\otimes2\otimes2$ subspaces (see text).}\label{tab:highdim}
    \begin{ruledtabular}
        \begin{tabular}{lccc}
            Configuration & $t=0.01$ & $t=0.02$ & $t=0.05$ \\
            \hline
            $2\otimes2\otimes3$ & $8.42\times10^{-5}$ & $4.76\times10^{-4}$ & $3.60\times10^{-3}$ \\
            $3\otimes2\otimes2$ & $8.42\times10^{-5}$ & $4.76\times10^{-4}$ & $3.60\times10^{-3}$ \\
            $2\otimes3\otimes3$ & $8.37\times10^{-5}$ & $4.91\times10^{-4}$ & $3.60\times10^{-3}$ \\
        \end{tabular}
    \end{ruledtabular}
\end{table}

The smallest gaps found are comparable to those in the three-qubit case. However, the penalty minimizers typically lie in embedded $2\otimes2\otimes2$ subspaces, limiting the evidence they provide for genuinely higher-dimensional states. We additionally use sequential quadratic programming to maximize $N_{AC}$ subject to $\Delta=0$. The largest reported values are $3.9\times10^{-7}$ on $3\otimes2\otimes2$ and zero on $3\otimes3\otimes2$, with the former a small numerical residual rather than a certified violation at exact equality. A scan of $4.5\times10^5$ random rank-two states on $3\otimes2\otimes2$, $3\otimes3\otimes2$, and $3\otimes3\otimes3$ finds no instance with $\Delta<10^{-3}$ and $N_{AC}>10^{-4}$.

The observed negative inertia indices reach four on $3\otimes2\otimes2$ and six on $3\otimes3\otimes3$. Starting the penalty search from states with $n_-(X)=4$ gives a positive gap of $5.05\times10^{-4}$ at target $t=0.02$. Such initialization probes a higher-inertia region, although it does not guarantee that the optimized state retains that inertia. These searches reveal no certified violation of \eqref{D}.

A useful contrast is provided by the partial negativity $\hat N$: a pure-state counterexample on $\mathbb{C}^3\otimes\mathbb{C}^2\otimes\mathbb{C}^2$ is known~\cite{guo2023}, whereas the standard negativity satisfies \eqref{D} on all tripartite pure states~\cite{he2015,lyu2026}. Whether this property extends to rank-two states in arbitrary finite dimensions remains open. To facilitate a higher-dimensional analysis, we reformulate the equality condition in terms of an orthogonal projector.

Let $X=\rho^{T_A}$. The equality $N_{A|BC}=N_{AB}$ holds if and only if there exists an orthogonal projector $\Pi$ on $\mathcal{H}_A\otimes\mathcal{H}_B$ such that, with $P=\Pi\otimes I_C$,
\begin{equation}
    [X,P]=0,\quad PXP\leq0,\quad
    (I-P)X(I-P)\geq0.
    \label{eq:projector-condition}
\end{equation}
The forward implication follows by choosing $\Pi$ as the negative spectral projector of $\rho_{AB}^{T_A}$ and using the support orthogonality of the reduced positive and negative parts. Conversely, the two diagonal blocks have opposite signs and retain orthogonal supports under $\ptr{C}$, ensuring trace-norm preservation.

For a rank-two state written as $\rho=GG^\dagger$, where $G\in\mathbb{C}^{d_Ad_Bd_C\times2}$ has full column rank and $\Tr(GG^\dagger)=1$, the problem thus reduces to determining whether Eq.~\eqref{eq:projector-condition} implies $\ptr{B}(GG^\dagger)^{T_A}\geq0$. This algebraic formulation, together with the structural result and numerical evidence presented above, motivates the following conjecture.

\begin{conjecture}
    Every rank-two state $\rho_{ABC}$ on $\mathbb{C}^{d_A}\otimes\mathbb{C}^{d_B}\otimes\mathbb{C}^{d_C}$ with finite local dimensions satisfies $N_{A|BC}=N_{AB}\Rightarrow N_{AC}=0$.
\end{conjecture}

%%%%%%%%%%%%%%%%%%%%%%%%%%%%%%%%%%%%%%%%%%%%%%%%%%%%%%%%%%%%%%%%%%%%%%%%%%%%%%%%%%%%%%%%%%%%%%%%%%%%%%%%%%%%%%
\section{Entanglement monotones known to be non-monogamous}\label{sec:nonmono}
%%%%%%%%%%%%%%%%%%%%%%%%%%%%%%%%%%%%%%%%%%%%%%%%%%%%%%%%%%%%%%%%%%%%%%%%%%%%%%%%%%%%%%%%%%%%%%%%%%%%%%%%%%%%%%

\begin{table*}
	\caption{Entanglement monotones reported to be non-monogamous in Refs.~\cite{guo2023,guojin2025}. Here $\lambda_{\min}$ is the smallest nonzero Schmidt coefficient, $r(\rho)$ the Schmidt rank, $\delta_i$ the eigenvalues of $\rho_A$, $\lambda_{\max}$ the largest eigenvalue, and $\norm{\cdot}$ the operator norm. A measure is called faithful if it vanishes only on separable states (for the Schmidt number the separable value is $S_r=1$); ``$\times$ (PPT)'' means that the measure also vanishes on entangled states with positive partial transpose. Note that $E_2$ and $E_G$ define the same monotone: their reduced functions coincide and both are convex-roof extended; they are listed separately because they arose from different constructions in the literature.}\label{tab:nonmono}
	\begin{ruledtabular}
		\begin{tabular}{llll}
			Measure & Reduced function $h(\rho_A)$ & Faithful? & Status \\
			\hline
			Partial-norm $E_2$ & $1-\norm{\rho_A}$ & $\checkmark$~\cite{guo2023} & not monogamous~\cite{guo2023} \\
			Minimal partial-norm $E_{\min}$ & $\norm{\rho_A}_{\min}=\lambda_{\min}^2$ & $\checkmark$~\cite{guo2023} & not monogamous~\cite{guo2023} \\
			Reinforced minimal partial-norm $E_{\min}'$ & $r(\rho_A)\norm{\rho_A}_{\min}$ & $\checkmark$~\cite{guo2023} & not monogamous~\cite{guo2023} \\
			Partial negativity $\hat N$ & $\sqrt{\delta_1\delta_2}$ & $\times$ (PPT)~\cite{guo2023} & not monogamous for $\dim\mathcal{H}_A>2$~\cite{guo2023} \\
			Logarithmic partial negativity $\hat N_l$ & $\log_2(1+\sqrt{\delta_1\delta_2})$ & $\times$ (PPT)~\cite{guo2023} & not monogamous~\cite{guo2023} \\
			Schmidt number $S_r$ & $r(\rho_A)$ & $\checkmark$~\cite{terhalhorodecki2000} & not monogamous~\cite{guo2023,guojin2025} \\
			Geometric measure $E_G$ & $1-\lambda_{\max}(\rho_A)$ & $\checkmark$~\cite{guojin2025} & not monogamous~\cite{guojin2025} \\
			Negativity $N$ (this work) & $\tfrac12[(\mathrm{Tr}\sqrt{\rho_A})^2-1]$ & $\times$ (PPT)~\cite{vidalwerner2002} & not monogamous on mixed states
		\end{tabular}
	\end{ruledtabular}
\end{table*}

The failure of $N$ is not isolated. Guo~\cite{guo2023} and the recent topical review~\cite{guojin2025} catalog a family of entanglement monotones for which the disentangling condition \eqref{D} provably fails; they are collected in Table~\ref{tab:nonmono}. The common feature is that their reduced functions capture only part of the eigenvalue spectrum of $\rho_A$ and are concave but not strictly concave (the Schmidt number is the extreme case, depending on the rank alone). Guo introduced the term \textit{informationally complete} for a monotone whose reduced function depends on all eigenvalues, and conjectured that every informationally complete monotone is monogamous~\cite{guo2023}. The negativity was explicitly listed as informationally complete, while non-convex-roof strict monotones other than squashed entanglement were left as an open case. Sections~\ref{sec:rank3} and \ref{sec:rank2} settle that case in the negative: $h_N(\rho)=\tfrac12[(\mathrm{Tr}\sqrt{\rho})^2-1]$ is strictly concave~\cite{guogour2019,guojin2025}, so $N$ is informationally complete, yet it is not monogamous. Informational completeness (equivalently, strict concavity of $h$) is therefore not sufficient; what the convex-roof construction adds is precisely the removal of the convexity gap of Proposition~\ref{prop:gap}.

For completeness we recall the definitions used in the table. Let $\ket{\psi}$ have Schmidt coefficients $\sqrt{\delta_1}\ge\cdots\ge\sqrt{\delta_r}>0$ and let $\rho_A=\ptr{B}\ket{\psi}\!\bra{\psi}$. Vidal's monotone~\cite{vidal1999} is
\[
E_{V-k}(\ket{\psi})=\sum_{i=k}^r\delta_i ,
\]
the case $k=2$ being the \textit{partial norm} $E_2$, extended to mixed states by the convex roof~\cite{guo2023}. The \textit{minimal} and \textit{reinforced minimal partial norms} are~\cite{guo2023}
\[
\begin{aligned}
	E_{\min}(\ket{\psi})&=\lambda_{\min}^2,\\
	E_{\min}'(\ket{\psi})&=r\lambda_{\min}^2 ,
\end{aligned}
\]
with $\lambda_{\min}^2=\delta_r$, again with convex-roof extensions. The \textit{partial negativity} is the operator norm of the negative part of the partially transposed state~\cite{guo2023},
\[
\hat N(\rho)=\norm{(-\rho^{T_A})_+} ,
\]
whose pure-state value is $\sqrt{\delta_1\delta_2}$, and its logarithmic version is
\[
\hat N_l(\rho)=\log_2[1+\hat N(\rho)] .
\]
The \textit{Schmidt number} is~\cite{terhalhorodecki2000}
\[
\begin{aligned}
	S_r(\ket{\psi})&=r(\rho_A),\\
	S_r(\rho)&=\min_{\{p_i,\ket{\psi_i}\}}\max_i S_r(\ket{\psi_i}) ,
\end{aligned}
\]
for pure and mixed states, respectively. The \textit{geometric measure} is~\cite{shimony1995,guojin2025}
\[
	E_G(\ket{\psi})
	=1-\max_{\ket{\phi}\ \mathrm{product}}\abs{\langle\phi|\psi\rangle}^2
	=1-\lambda_{\max}(\rho_A) ,
\]
also convex-roof extended. Finally, the negativity and its reduced function are~\cite{vidalwerner2002,guogour2019}
\[
\begin{aligned}
	N(\rho)&=\frac{\norm{\rho^{T_A}}_1-1}{2},\\
	h_N(\rho_A)&=\tfrac12\big[(\Tr\sqrt{\rho_A})^2-1\big] .
\end{aligned}
\]

The faithfulness column of Table~\ref{tab:nonmono} is worth commenting on, because it sharpens the relation between faithfulness and monogamy. The convex-roof monotones $E_2$, $E_{\min}$, $E_{\min}'$ and $E_G$ are faithful because their defining reduced functions vanish only on pure $\rho_A$, i.e.\ only on product vectors; for the Schmidt number the reduced function $r(\rho_A)$ equals one on pure $\rho_A$, and the separable value of $S_r$ is one. In each case the convex roof assumes its separable value exactly on separable states, yet every one of these measures fails the disentangling condition~\cite{guo2023,guojin2025}. Faithfulness is therefore compatible with the failure of monogamy: it is neither necessary nor sufficient (Sec.~\ref{sec:faithful}). The non-faithful entries are precisely those defined directly from the partial transpose, $\hat N$, $\hat N_l$ and $N$: each vanishes on every PPT state, including bound entangled states with positive partial transpose. For the convex roof $\hat N_F$ of the partial negativity $\hat N$ and the convex roof $\Ncrg$ of the negativity, the situation changes, since the pure-state values $\sqrt{\delta_1\delta_2}$ and $h_N$ vanish only on product vectors; both roofs are faithful, and $\Ncrg$ is also monogamous~\cite{guogour2019}, whereas $\hat N_F$ is not, as the counterexample of Ref.~\cite{guo2023} shows.

%%%%%%%%%%%%%%%%%%%%%%%%%%%%%%%%%%%%%%%%%%%%%%%%%%%%%%%%%%%%%%%%%%%%%%%%%%%%%%%%
\section{Faithfulness, strict concavity, and monogamy}
\label{sec:faithful}
%%%%%%%%%%%%%%%%%%%%%%%%%%%%%%%%%%%%%%%%%%%%%%%%%%%%%%%%%%%%%%%%%%%%%%%%%%%%%%%%

\begin{table}[htp]
	\caption{Comparison of faithfulness (F), strict concavity of the reduced function $h$ (SC), convex-roof construction (CR), and monogamy (M) in the sense of the disentangling condition; a checkmark (cross) indicates
		that the property holds (fails). Here $E_F$ is the entanglement of formation,
		$E_{\mathrm{sq}}$ is squashed entanglement, $E_h$ is the convex-roof monotone
		generated by $h(\rho)=\min\{S(\rho),1\}$, and $G$-concurrence is the monotone
		of Ref.~\cite{gourguo2018}. The statements for the $G$-concurrence refer to
		equal local dimensions $d\geq3$.}
	\label{tab:faithfulness-monogamy}
	\begin{ruledtabular}
		\begin{tabular}{lcccc}
			Measure & F & SC & CR & M \\
			\hline
			$N$                  & $\times$     & $\checkmark$ & $\times$     & $\times$ \\
			$N^{\mathrm{cr}}$    & $\checkmark$ & $\checkmark$ & $\checkmark$ & $\checkmark$ \\
			$E_F$                & $\checkmark$ & $\checkmark$ & $\checkmark$ & $\checkmark$ \\
			$G$-concurrence      & $\times$     & $\times$     & $\checkmark$ & $\checkmark$ \\
			$E_{\mathrm{sq}}$    & $\checkmark$ & $\checkmark$ & $\times$     & $\checkmark$ \\
			$E_h$                & $\checkmark$ & $\times$     & $\checkmark$ & $\times$
		\end{tabular}
	\end{ruledtabular}
\end{table}

An entanglement measure $E$ is \textit{faithful} if $E(\rho)=0$ if and only if $\rho$ is separable with respect to the relevant notion of separability~\cite{guojin2025}. Faithfulness concerns the detection of entanglement, whereas monogamy constrains its distribution among subsystems. Neither property generally implies the other. For example, the convex-roof $G$-concurrence satisfies the disentangling condition on $\mathbb{C}^{d}\otimes\mathbb{C}^{d}\otimes\mathbb{C}^{d}$~\cite{gourguo2018}, although it vanishes on entangled pure states of deficient Schmidt rank for $d\geq3$. Thus faithfulness is not necessary for monogamy.

Conversely, faithfulness is not sufficient for monogamy, even within the class of convex-roof entanglement monotones. Consider the reduced function $h(\rho)=\min\{S(\rho),1\}$, where $S$ is the von Neumann entropy in bits. Since $h$ is unitarily invariant, concave, and vanishes precisely on pure states, its associated convex-roof entanglement monotone $E_h$ is faithful. Let $A=A_1A_2$ and consider the pure state
\begin{equation}
	\ket{\Psi}_{ABC}
	=\ket{\Phi^+}_{A_1B}\otimes\ket{\Phi^+}_{A_2C},
	\label{eq:faithful-counterexample}
\end{equation}
where $\ket{\Phi^+}=(\ket{00}+\ket{11})/\sqrt{2}$. Since $\rho_A=I_4/4$, we have $E_h(A|BC)=1$. The $AB$ reduction is $\rho_{AB}=\ket{\Phi^+}\!\bra{\Phi^+}_{A_1B}\otimes I_{A_2}/2$, and every normalized pure state in its support has the form $\ket{\Phi^+}_{A_1B}\otimes\ket{\chi}_{A_2}$, with entanglement $E_h=1$. By symmetry, the same holds for the $AC$ reduction. Consequently,
\begin{equation}
	E_h(A|BC)=E_h(AB)=E_h(AC)=1,
	\label{eq:faithful-violation}
\end{equation}
which violates the disentangling condition. Hence neither faithfulness nor its combination with the convex-roof construction is sufficient for monogamy.

A sufficient condition is instead provided by the strict concavity of the reduced function $h$. As established in Ref.~\cite{guogour2019}, strict concavity ensures pure-state monogamy, while the convex-roof construction extends this property to mixed states. More generally, a convex-roof entanglement monotone is monogamous on mixed states if and only if it is monogamous on pure states~\cite{gourguo2018}. Strict concavity is therefore sufficient, but not necessary in general, as illustrated by the $G$-concurrence, whose reduced function is not strictly concave on the boundary of the state space. Nor is the convex-roof construction necessary for mixed-state monogamy, as exemplified by squashed entanglement~\cite{koashi2004}.

The standard negativity illustrates the importance of the mixed-state extension. Although its reduced function $h_N(\rho)=[(\Tr\sqrt{\rho})^2-1]/2$ is strictly concave, the standard negativity vanishes on PPT entangled states~\cite{vidalwerner2002} and violates the disentangling condition on mixed states, as established in Sec.~\ref{sec:rank3}. Its convex-roof extension $\Ncrg$, by contrast, is both faithful and monogamous~\cite{guogour2019,lyu2026}. These properties have distinct mathematical origins: faithfulness follows from the vanishing of pure-state negativity precisely on product states and the attainment of the convex-roof minimum, whereas monogamy follows from the strict concavity of $h_N$ together with the convex-roof construction.

For the standard negativity, the convexity gap $\Ncr{A|BC}-N_{A|BC}$ is more directly related to the failure of monogamy. Proposition~\ref{prop:gap} establishes that a positive gap is necessary, but not sufficient, for a violation of \eqref{D} (Example~\ref{eg:gapcex}). Likewise, Eq.~\eqref{eq:cr} implies that a violation of the monogamy inequality~\eqref{eq:sq} requires a positive gap, and Proposition~\ref{prop:gapstruct} characterizes the states for which the gap vanishes. The exact counterexamples in Secs.~\ref{sec:rank3} and~\ref{sec:rank2} illustrate these two types of violation, respectively. Nonfaithfulness, by contrast, concerns the inability of the standard negativity to detect PPT entanglement.

Finally, the no-go theorem of Lancien \textit{et al.}~\cite{lancien2016} concerns dimension-independent quantitative monogamy relations under additional assumptions, including additivity, suitable normalization, and geometric faithfulness. It does not preclude the coexistence of faithfulness and monogamy in the sense of the disentangling condition. Moreover, the standard negativity is not additive, since $N(\rho\otimes\sigma)=N(\rho)+N(\sigma)+2N(\rho)N(\sigma)$, whereas logarithmic negativity is additive. Our counterexamples therefore establish the non-monogamy of the standard negativity independently of that theorem. %The challenge remains to identify an entanglement measure that is simultaneously faithful, computationally accessible, and monogamous~\cite{guojin2025}.


\begin{thebibliography}{99}
\bibitem{terhal2004} B.\ M.\ Terhal, Is entanglement monogamous?, IBM J.\ Res.\ Dev.\ \textbf{48}, 71 (2004).

\bibitem{pawlowski2010} M.\ Paw{\l}owski, Security proof for cryptographic protocols based only on the monogamy of Bell's inequality violations, Phys.\ Rev.\ A \textbf{82}, 032313 (2010).

\bibitem{tomamichel2013} M.\ Tomamichel, S.\ Fehr, J.\ Kaniewski, and S.\ Wehner, A monogamy-of-entanglement game with applications to device-independent quantum cryptography, New J.\ Phys.\ \textbf{15}, 103002 (2013).

\bibitem{brandao2013} F.\ G.\ S.\ L.\ Brand{\~a}o and M.\ Horodecki, An area law for entanglement from exponential decay of correlations, Nat.\ Phys.\ \textbf{9}, 721 (2013).

\bibitem{amps2013} A.\ Almheiri, D.\ Marolf, J.\ Polchinski, and J.\ Sully, Black holes: complementarity or firewalls?, J.\ High Energy Phys.\ \textbf{02} (2013) 062.

\bibitem{horodecki2009} R.\ Horodecki, P.\ Horodecki, M.\ Horodecki, and K.\ Horodecki, Quantum entanglement, Rev.\ Mod.\ Phys.\ \textbf{81}, 865 (2009).

\bibitem{zong2022} X.-L.\ Zong, H.-H.\ Yin, W.\ Song, and Z.-L.\ Cao, Monogamy of quantum entanglement, Front.\ Phys.\ \textbf{10}, 880560 (2022).

\bibitem{guojin2025} Y.\ Guo and Z.-X.\ Jin, Measure of entanglement and the monogamy relation: a topical review, arXiv:2512.21992v1 (2025).

\bibitem{dong2026} D.-D.\ Dong, X.-K.\ Song, L.\ Ye, D.\ Wang, and G.\ Adesso, Maximum residual strong monogamy inequality for multiqubit entanglement, Phys.\ Rev.\ A \textbf{113}, 022444 (2026).

\bibitem{wanggao2026} C.\ Wang and L.\ Gao, Tighter monogamy and polygamy relations in multiparty quantum systems, arXiv:2603.12539 (2026).

\bibitem{gaowang2026} L.\ Gao and C.\ Wang, Tight trade-off between internal, assisted, and external entanglement, arXiv:2604.17867 (2026).

\bibitem{ckw2000} V.\ Coffman, J.\ Kundu, and W.\ K.\ Wootters, Distributed entanglement, Phys.\ Rev.\ A \textbf{61}, 052306 (2000).

\bibitem{osborne2006} T.\ J.\ Osborne and F.\ Verstraete, General monogamy inequality for bipartite qubit entanglement, Phys.\ Rev.\ Lett.\ \textbf{96}, 220503 (2006).

\bibitem{regula2014} B.\ Regula, S.\ Di Martino, S.\ Lee, and G.\ Adesso, Strong monogamy conjecture for multiqubit entanglement: The four-qubit case, Phys.\ Rev.\ Lett.\ \textbf{113}, 110501 (2014).

\bibitem{ou2007} Y.-C.\ Ou, Violation of monogamy inequality for higher-dimensional objects, Phys.\ Rev.\ A \textbf{75}, 034305 (2007).

\bibitem{kim2009} J.\ S.\ Kim, A.\ Das, and B.\ C.\ Sanders, Entanglement monogamy of multipartite higher-dimensional quantum systems using convex-roof extended negativity, Phys.\ Rev.\ A \textbf{79}, 012329 (2009).

\bibitem{koashi2004} M.\ Koashi and A.\ Winter, Monogamy of quantum entanglement and other correlations, Phys.\ Rev.\ A \textbf{69}, 022309 (2004).

\bibitem{huang2014} Y.\ Huang, Computing quantum discord is NP-complete, New J.\ Phys.\ \textbf{16}, 033027 (2014).

\bibitem{lancien2016} C.\ Lancien, S.\ Di Martino, M.\ Huber, M.\ Piani, G.\ Adesso, and A.\ Winter, Should entanglement measures be monogamous or faithful?, Phys.\ Rev.\ Lett.\ \textbf{117}, 060501 (2016).

\bibitem{vidalwerner2002} G.\ Vidal and R.\ F.\ Werner, Computable measure of entanglement, Phys.\ Rev.\ A \textbf{65}, 032314 (2002).

\bibitem{he2015} H.\ He and G.\ Vidal, Disentangling theorem and monogamy for entanglement negativity, Phys.\ Rev.\ A \textbf{91}, 012339 (2015).

\bibitem{oufan2007} Y.-C.\ Ou and H.\ Fan, Monogamy inequality in terms of negativity for three-qubit states, Phys.\ Rev.\ A \textbf{75}, 062308 (2007).

\bibitem{luo2015} Y.\ Luo and Y.\ Li, Monogamy of $\alpha$th power entanglement measurement in qubit systems, Ann.\ Phys.\ \textbf{362}, 511 (2015).

\bibitem{gao2021} L.-M.\ Gao, F.-L.\ Yan, and T.\ Gao, Monogamy of nonconvex entanglement measures, Results Phys.\ \textbf{31}, 104983 (2021).

\bibitem{lyu2026} L.\ Lyu, Quantum negativity is monogamous, arXiv:2611.40361 (2026).

\bibitem{allen2017} G.\ W.\ Allen and D.\ A.\ Meyer, Polynomial monogamy relations for entanglement negativity, Phys.\ Rev.\ Lett.\ \textbf{118}, 080402 (2017).

\bibitem{yang2018} Y.\ Yang, W.\ Chen, G.\ Li, and Z.-J.\ Zheng, Generalized monogamy inequalities and upper bounds of negativity for multiqubit systems, Phys.\ Rev.\ A \textbf{97}, 012336 (2018).

\bibitem{kim2018} J.\ S.\ Kim, Negativity and tight constraints of multiqubit entanglement, Phys.\ Rev.\ A \textbf{97}, 012334 (2018).

\bibitem{lee2003} S.\ Lee, D.\ P.\ Chi, S.\ D.\ Oh, and J.\ Kim, Convex-roof extended negativity as an entanglement measure for bipartite quantum systems, Phys.\ Rev.\ A \textbf{68}, 062304 (2003).

\bibitem{gourguo2018} G.\ Gour and Y.\ Guo, Monogamy of entanglement without inequalities, Quantum \textbf{2}, 81 (2018).

\bibitem{guogour2019} Y.\ Guo and G.\ Gour, Monogamy of the entanglement of formation, Phys.\ Rev.\ A \textbf{99}, 042305 (2019).

\bibitem{bai2014} Y.-K.\ Bai, Y.-F.\ Xu, and Z.\ D.\ Wang, General monogamy relation for the entanglement of formation in multiqubit systems, Phys.\ Rev.\ Lett.\ \textbf{113}, 100503 (2014).


\bibitem{guo2023} Y.\ Guo, Partial-norm of entanglement: entanglement monotones that are not monogamous, New J.\ Phys.\ \textbf{25}, 083047 (2023).


\bibitem{uhlmann1998} A.\ Uhlmann, Entropy and optimal decompositions of states relative to a maximal commutative subalgebra, Open Syst.\ Inf.\ Dyn.\ \textbf{5}, 209 (1998).

\bibitem{vidal2000} G.\ Vidal, Entanglement monotones, J.\ Mod.\ Opt.\ \textbf{47}, 355 (2000).

\bibitem{vidal1999} G.\ Vidal, Entanglement of pure states for a single copy, Phys.\ Rev.\ Lett.\ \textbf{83}, 1046 (1999).

\bibitem{terhalhorodecki2000} B.\ M.\ Terhal and P.\ Horodecki, Schmidt number for density matrices, Phys.\ Rev.\ A \textbf{61}, 040301(R) (2000).

\bibitem{shimony1995} A.\ Shimony, Degree of entanglement, Ann.\ N.\ Y.\ Acad.\ Sci.\ \textbf{755}, 675 (1995).

\bibitem{kumar2016} A.\ Kumar, Conditions for monogamy of quantum correlations in multipartite systems, Phys.\ Lett.\ A \textbf{380}, 3044 (2016).

\bibitem{wootters1998} W.\ K.\ Wootters, Entanglement of formation of an arbitrary state of two qubits, Phys.\ Rev.\ Lett.\ \textbf{80}, 2245 (1998).

\bibitem{bennett1999} C.\ H.\ Bennett, D.\ P.\ DiVincenzo, T.\ Mor, P.\ W.\ Shor, J.\ A.\ Smolin, and B.\ M.\ Terhal, Unextendible product bases and bound entanglement, Phys.\ Rev.\ Lett.\ \textbf{82}, 5385 (1999).




\end{thebibliography}
\end{document}